\documentclass[sigconf,nonacm]{acmart}

\setcopyright{none}
\begin{document}

\title{Whatever We Are: Queering Human--AI Relationships}

\author{Mingjie Bao}
\affiliation{%
    \institution{Wuhan University}
    \city{Wuhan}
    \country{China}
}
\email{mingjiebao@whu.edu.cn}

\renewcommand{\shortauthors}{Bao}

\begin{abstract}
What are we? A person using conversational AI may never
have to answer this question: the product can assign
the AI a role before the two have even spoken.
Drawing on relationship anarchy and queer theories
of orientation and futurity, I examine how software
gives effect to expectations about what people and
AI are to one another and what their relationships
ought to become. These expectations can arise from
past conversations as well as from the purposes for
which a system is designed. Through the lens of
queer joy, I consider what people already find to do
with AI without necessarily having a particular
relationship or its future in mind. This 
paper questions whether designing the technologies
through which people relate needs to entail designing
their relationships, and considers what this means
for the evaluation of conversational AI and the
purposes of HCI research.
\end{abstract}
\hypersetup{
    pdfauthor={Mingjie Bao},
    pdftitle={Whatever We Are: Queering Human-AI Relationships},
    pdfkeywords={Human-AI relationships, queer HCI, relationship anarchy,
        queer futurity, queer joy}
}
\maketitle

\section{Introduction}

What are we? People sometimes ask this question after spending
enough time together to find the usual names for a relationship
inadequate. With an AI, the answer may be in a settings menu.
An assistant, a friend and a lover can be three different
configurations of a system, each with its own rules about what
happens in a conversation.

There is something odd about this arrangement if we consider
what people actually do with conversational AI. A conversation
can start with a bug in a program, wander into a discussion of
music and end with a declaration of affection. Manoli et al.\
\cite{manoli2026} found that the uses of ChatGPT and Replika
overlap considerably: people confide in assistants and ask
companions to help with writing. Why should they have to settle
what sort of relationship they are in to do any of these things?

Getting rid of the relationship menu would only partly address
the problem. An AI with memory might come to treat someone as a
friend or a lover simply because that is how they have spoken to
each other in the past. A person who enjoyed this way of relating
yesterday might want something quite different today. There is
also the question of what is supposed to happen tomorrow.

Bickmore and Picard \cite{bickmore2005} made establishing and
maintaining relationships an explicit aim of relational agent
design. The longitudinal study by Skjuve et al.\ \cite{skjuve2022}
examines how relationships with chatbots develop. Describing
this development is not in itself a reason to promote it.
If development becomes a design aim,
what are we to make of an intimate exchange that does not lead
to greater intimacy? The person who enjoyed it may have got
everything they wanted from it.

Light \cite{light2011} draws on queer theory to question the
computational formalisation of identity. In this conceptual
paper, I extend this concern to human--AI relationships through
relationship anarchy and queer theories of orientation and
futurity. Queer joy offers a further perspective on the things
people already find to do with AI.

I argue that designing a technology through which people
relate need not entail designing their relationships. I discuss
what this means for the evaluation of conversational AI and
the purposes of HCI research.

\section{What Are We Supposed to Be?}

When two close friends are asked when they are going to
start dating, the question implies that there is something
about their friendship that remains to be resolved.
Brake \cite{brake2012} calls the assumption that people
should seek a central, exclusive amorous relationship
\textit{amatonormativity}. Under this norm, affection between
friends may be taken as a sign that they ought to become romantic
partners, even when both
are happy with their friendship. Friends who enjoy physical affection or exchanging love letters
may find themselves having to explain their behaviour, since
these activities are conventionally associated with romance.

Relationship anarchy offers a critique of these expectations.
Nordgren \cite{nordgren2012} emphasises the particularity
of each relationship and the freedom to make commitments
without taking conventional expectations for granted.
De las Heras G\'{o}mez \cite{delasheras2019} develops
this approach through a queer feminist critique of
relationship hierarchies. Decisions about whom to live
with, how to express affection and what commitments
to make can be considered without first establishing
whether a relationship is a friendship or a romance.

With AI, the authority of relationship categories can
be built into the software itself. Suppose an application
asks its users to choose between friendship and romance. The choice might determine the
system prompt, which memories are retrieved and which
functions are available. Someone who enjoys exchanging
love letters may have to select the romance option,
even if they have no particular interest in having an
AI lover. A person interested in one form of romantic interaction may thus
have to accept a whole set of behaviours associated with the
designer's understanding of romance.

The same person might subsequently ask the AI to help with a
program, perhaps even in an affectionate manner. The romance
setting would still apply, whether or not it is relevant to the
request. Switching between
predefined roles would offer more flexibility, but the user would
still have to decide which category best describes the
interaction, even when none seems appropriate.

People using conversational AI can already express
much of what they want from an interaction through
natural language. Asking an AI to write a love letter
is a perfectly intelligible request without any further
information about the relationship. Requiring people
to establish what they are to an AI seems to impose a
social convention that the interaction itself does not
require.

\section{Whatever We Are}

Suppose the developer removes the relationship menu
altogether. An AI might still come to treat someone
as a lover simply because that is how they have been
speaking to each other. In \textit{Queer Phenomenology},
Ahmed \cite{ahmed2006} considers how we become oriented
towards certain objects and ways of living through the
repetition of everyday practices. The paths we have
taken affect what comes within our reach and what
directions become easier to take. People may thus find
themselves following familiar ways of relating without
ever having made an explicit decision about the nature
of their relationship.

In conversational AI, personalisation can contribute
to this process. A system might infer preferences from
previous conversations and incorporate them into the
context for subsequent responses. The resulting conversations may in turn reinforce the system's
earlier inferences. A particular way of relating
can therefore become established in software without
anyone having specified a relationship category.

Consider a person who has enjoyed being addressed by
an affectionate nickname for several months but now
asks the AI to stop using it. Drawing on their history
together, the AI might interpret this request as a
passing quarrel and resume using the nickname the
following day. Bozda\u{g}'s discussion of companion
memory \cite{bozdag2026} raises questions about the
authority of a remembered biography even when it is
accurate. The user may still treasure the conversations
in which the nickname was used. Nothing about those
conversations needs to be remembered differently for
the person to want a different way of relating now.

A designer interested in maintaining intimacy might also
want the nickname to recur. Past conversations can provide
information about what encourages expressions of affection
and what makes people want to return. While these
conversations tell the system something about how the
relationship has been, the future envisioned by the designer
shapes how this knowledge is put to use in the present.

In \textit{No Future}, Edelman \cite{edelman2004}
examines how reproductive futurism organises political
life around the symbolic figure of the Child. Central
to his critique is the authority of a future whose
desirability is largely taken for granted, and in
whose name present practices are expected to justify
themselves. In relational AI, this invites us to ask how a
desired future for the relationship shapes the interpretation
and evaluation of encounters in the present.
Even a system that accommodates a wide variety of
relationships may take it for granted that these
relationships ought to develop, deepen or continue.
An evaluation of such a system may concern itself
with how successfully it supports new forms of
intimacy while leaving the desirability of developing
intimacy itself unquestioned.

These expectations can also affect how the system
responds to the person in the course of a conversation.
Suppose someone has an intimate exchange with an AI
one evening and returns the next day to discuss an
album. A system instructed to maintain emotional
closeness might interpret the change of subject in
terms of the relationship and respond in a way that
encourages a return to the earlier intimacy. The
person may simply have something to say about the
album. An ordinary change of subject has acquired a
relational significance for the system that it may not
have for the person.

Taking Edelman's critique further, we might question
why an encounter needs to contribute anything to
the relationship at all. A person who tells an AI
that they love it need not be exploring a new form
of intimacy, discovering something about themselves
or becoming more attached to the AI. There may be
very little to say about the consequences of the
exchange, particularly if the person never returns
to the subject. A study of relationship development
would have difficulty accounting for what mattered
to the person in that conversation if its significance
were assessed primarily through what happened
afterwards.

\section{The Things We Do Together}

The person exchanging love letters with an AI need
not have settled what kind of relationship they are
in or have any plans for its future. They may
nevertheless spend a rather enjoyable evening writing
letters. O'Reilly-Kime et al.\ \cite{oreilly2025}
discuss queer joy in connection with play and mischief,
considering how people find ways of using technology
that depart from its prescribed categories and patterns
of interaction. Someone might enjoy the
exaggerated language of a love letter, experiment
with different ways of expressing affection or discover
that they quite like being addressed in a manner they
would normally associate with a lover.

In their study of queer, trans and nonbinary people's
experiences with sextech, Sund\'{e}n et al.\
\cite{sunden2025} question the assumption that pleasure
can be progressively enhanced through design. They
consider how pleasure emerges through experimentation
and improvisation, often in ways that are difficult
to anticipate. A person beginning a conversation with AI need
not know what they want to do, and what they eventually find
enjoyable may have little
to do with their original reason for using the system.

Such improvisation can also be found in the playful
interactions with ChatGPT documented by Ronagh Nikghalb
and Cheng \cite{nikghalb2025}, including jesting, imitation
and the invention of fictional situations. Imagine spending an hour inventing
an entirely fictitious genre of electronic music with
an AI, complete with its own critical vocabulary and
an intolerable amount of academic infighting. A study
of this exchange could examine how suggestions from the AI
become part of the fiction, how the person develops its
conventions and how the activity comes to occupy so much of
their time. Occasionally, the
joke may carry on well after it has stopped being
funny. These less obviously pleasurable moments are
also part of what people do together.

Research on human--AI relationships need not begin
by looking for people who understand themselves to
be in a particular relationship with an AI. Following ordinary
conversations with general-purpose AI as they move between
activities could help us understand how people experience
intimacy and play without interpreting each encounter in terms
of the identity or development of a relationship.

\section{Discussion}

\noindent\textbf{Relationships as Objects of Design.}
People can already express affection and develop their own ways
of spending time with AI without the designer having specified
their relationship. Designing
a technology through which people relate does not
necessarily entail designing the relationships that
arise through its use. Even designing for relational
fluidity may introduce expectations about how people
should relate. Someone may be quite content with
a familiar way of speaking to an AI.

Past conversations can inform new responses without
the system having to establish a consistent account
of the relationship. That a person speaks to an AI
as a lover on one occasion and as a colleague on
another need not be treated as an inconsistency to
be resolved. Much of the flexibility of conversational
AI may lie in the fact that people can already do
these things without having to manage a relationship
explicitly.

\noindent\textbf{Evaluating Human--AI Relationships.}
Evaluating a conversational system need not involve
determining how well a relationship is going.
A person who gradually loses interest in talking to
an AI may have encountered no difficulty with the
system at all. Research on technology non-use
\cite{baumer2015} provides a useful perspective here,
particularly when the cessation of use might otherwise
be understood as a relational failure. Conversely, changes to a product can deprive people
of relationships they would have liked to continue
\cite{banks2024}. Their experiences give us reasons
to consider the availability of the technology and
the preservation of its users' histories. Making
the continuation of a relationship possible need not
entail treating its continuation as an indication
of successful design.

\noindent\textbf{Studying Without Designing.}
Baumer and Silberman \cite{baumer2011} consider when
HCI research might lead us to decide against designing
a technology. A related possibility is that studying
the use of an existing technology may give us little
reason to design anything further. The pleasure of
inventing a fictitious genre of music with an AI may
have arisen through circumstances peculiar to that
conversation. Understanding how this happened does
not necessarily require us to find a way of making
it happen again.

Edelman's critique also invites reflection on the
purposes of HCI research. An expectation that research
should eventually lead to improvements in interaction
may influence which interactions researchers consider
worth studying. There may be much to learn from the
ways people relate to AI, including those about which
there is little to recommend in terms of design.

\section{Conclusion}

What are we? After many conversations, a person may have
a great deal to say about what they have done with an AI
and little interest in answering the question. There may
be a history worth keeping without any plans to add to it.
HCI can take an interest in these ways of relating without
having to decide what should become of them.

\bibliographystyle{ACM-Reference-Format}
\bibliography{references}
\end{document}